\documentclass[superscriptaddress,a4paper, amsfonts, amssymb, amsmath, reprint, showkeys, nofootinbib, twoside,notitlepage,onecolumn]{revtex4-1}
\usepackage[normalem]{ulem}

\usepackage{amsmath,amstext}
\usepackage[T1]{fontenc}
\usepackage{amssymb}
\usepackage{graphicx}
\usepackage{ae,aecompl}

\DeclareFontFamily{OT1}{pzc}{}
\DeclareFontShape{OT1}{pzc}{m}{it}{<-> s * [1.10] pzcmi7t}{}
\DeclareMathAlphabet{\mathpzc}{OT1}{pzc}{m}{it}

\usepackage{hyperref}
\usepackage{amsmath}
\usepackage{amssymb}
\usepackage{mathtools}
\usepackage{bm}
\usepackage{cleveref}
\usepackage{tensor}
\usepackage{braket}
\usepackage{enumitem}
\usepackage{mhchem}
\usepackage{amsthm}
\usepackage{nccmath}
\usepackage{mathrsfs}
\usepackage{orcidlink}
\usepackage{upgreek}
\usepackage{color}

\newcommand{\cph}{c_{\text{ph}}}

\def\be{\begin{equation}}
\def\ee{\end{equation}}
\def\beq{\begin{eqnarray}}
\def\eeq{\end{eqnarray}}

\theoremstyle{definition}

\theoremstyle{theorem}

\begin{document}
\title{Finite-temperature boson stars}
\author{Gareth Arturo Marks \orcidlink{0009-0003-3160-9337}}
\email{gam54@cam.ac.uk}
\affiliation{DAMTP, Centre for Mathematical Sciences,
University of Cambridge, Wilberforce Road, Cambridge CB3 0WA, UK}
\author{Lorenzo Gavassino \orcidlink{0000-0002-6603-9253} } 
\affiliation{DAMTP, Centre for Mathematical Sciences,
University of Cambridge, Wilberforce Road, Cambridge CB3 0WA, UK}

\author{Alexander Soloviev
\orcidlink{0000-0001-9490-9263}} 
\email{alexander.soloviev@fmf.uni-lj.si}
\affiliation{Faculty of Mathematics and Physics, University of Ljubljana, Jadranska ulica 19, SI-1000 Ljubljana, Slovenia}
\author{Ulrich Sperhake
\orcidlink{0000-0002-3134-7088}}
\email{U.Sperhake@damtp.cam.ac.uk}
\affiliation{DAMTP, Centre for Mathematical Sciences,
University of Cambridge, Wilberforce Road, Cambridge CB3 0WA, UK}
\affiliation{Department of Physics and Astronomy, Johns Hopkins University,
3400 North Charles Street, Baltimore, Maryland 21218, USA}
\affiliation{{TAPIR 350-17, Caltech, 1200 E. California Boulevard,
Pasadena, California 91125, USA}}
\author{Seppe J. Staelens. \orcidlink{0000-0002-1262-1600}}
\email{ss3033@cam.ac.uk}
\affiliation{DAMTP, Centre for Mathematical Sciences,
University of Cambridge, Wilberforce Road, Cambridge CB3 0WA, UK}
\affiliation{Leuven Gravity Institute, KU Leuven,
Celestijnenlaan 200D box 2415, 3001 Leuven, Belgium}

\begin{abstract}
The complex scalar field describing a boson star is often interpreted as the order parameter of a Bose-Einstein condensate in the low-temperature regime. Standard statistical-mechanic arguments imply that, in the presence of self-interactions, such condensates should exhibit superfluid behavior. After confirming this expectation through a Landau-type argument, we construct a thermodynamically consistent two-component model for boson-star dynamics, in which the scalar field acts as a Gross-Pitaevskii order parameter while hydrodynamic variables describe the excitations. Finally, we determine the finite-temperature corrections to spherically symmetric equilibrium boson-star configurations.
Our results suggest that these corrections manifest themselves as a shell of thermal pressure enclosing the boson star's bulk, which can destabilize it above a certain temperature.
In particular, we find evidence that no stable, self-interacting boson stars can exist above a critical temperature that varies with the interaction strength, but that attains a global maximum.
\end{abstract} 
\maketitle

\section{Introduction}

Recent years have seen significant interest in the numerical modelling of \textit{boson stars} (BSs) \cite{Kaup:1968, Ruffini:1969qy}, self-gravitating configurations of a massive complex scalar field that is minimally coupled to gravity (see Ref.~\cite{Liebling_2023} for a review). The BS mass scales inversely with that of the scalar field; hence, certain ranges for the latter allow BSs to have masses comparable to stellar-mass or supermassive black holes (BHs). 
To this end, the scalar mass is typically in the ultralight regime (e.g.~$10^{-10} - 10^{-20}$ eV) where hypothetical particles beyond the Standard Model, such as the QCD axion, could form suitable candidates.
The dynamics of a BS are governed by the Einstein-Klein-Gordon equations of motion, which are well behaved and  straightforwardly handled by standard methods of numerical relativity \cite{Alcubierre:2008,Baumgarte:2010}.
All of the above makes BSs highly flexible, well-motivated models that can serve as exotic compact objects and/or dark matter candidates.
As a result, BSs have received extensive attention as 
gravitational-wave sources when present in binary mergers \cite{Palenzuela:2006wp, Palenzuela:2017kcg, Bezares:2017mzk, Clough:2018exo, Bezares:2018qwa, Helfer:2021brt, Bezares:2022obu, Sanchis-Gual:2022mkk, Evstafyeva:2022bpr, Cardoso:2022vpj,  Siemonsen:2023hko, Zhong:2023xll, Evstafyeva:2024qvp, Ge:2024itl, Evstafyeva:2026juq, Marks:2026xvo, Ning:2026qxs},
as dark matter haloes \cite{Sin_1994, Schive_2014, Mourelle_24, Mourelle_25} and as candidate BH mimickers more broadly \cite{Torres:2000dw, Guzman:2005bs, Macedo:2013jja, Vincent:2015xta, Vincent:2020dij,Rosa:2022toh, Rosa:2023qcv, Marks_2025, Staelens:2025wom,Staelens:2026rzb, Dyer:2026sox}.

Intriguingly, gravitational waves sourced by BS binaries can possess significant degeneracies with respect to binary BH waveforms, even when the BSs 
are far from the ultracompact regime in which they develop light rings \cite{Evstafyeva:2024qvp, Evstafyeva:2026juq}.
This motivates the systematic improvement of BS evolutions, so that waveforms can be extracted with sufficiently high precision to break degeneracies with the BH paradigm.
Recent work in this area has focused largely on improving the initial data of binaries involving BSs \cite{Helfer:2021brt,Evstafyeva_2023,Siemonsen_2023,Atteneder_2024,Marks:2026xvo, Ning:2026qxs, Doherty:2026yvb}.
However, in these studies the underlying matter model has remained unchanged, up to variations in the scalar field potential.
Solutions are often interpreted as a self-gravitating Bose-Einstein condensate (BEC) at zero temperature \cite{Herdeiro_2021}.
Under this interpretation, the complex scalar field plays the role of an order parameter. 
In the case of neutron star binaries, mergers are expected to be hot, out-of-equilibrium events, and the careful incorporation of finite-temperature effects is an active area of research \cite{Perego:2019adq, Hammond:2021vtv, Fields:2023bhs, Gittins:2024jui, doulis2026controllingartificialsurfaceheating}.
By analogy, then, it stands to reason that thermal effects will have an impact on the signatures produced by hypothetical BSs or other exotic compact objects.
As an example, accretion onto BSs has recently been considered in general-relativistic-magnetohydrodynamic simulations \cite{Olivares:2018abq, Jaramillo:2026ygy}, where it is shown that BSs can cast shadows in VLBI images due to the (temporal) stalling of matter away from the BS centre.
Incorporating thermal effects of the hot environment on the BS could further affect these processes, but also potentially help break degeneracies between supermassive BHs and BSs.


To date, however, no thermodynamically consistent model has been proposed that reduces to ordinary BSs in the limit of zero temperature.
Previous studies along these lines \cite{Chavanis:2011cz,Latifah:2014ima, Angulo:2022gpj, Aswathi:2023zzn} have used the usual Tolman-Oppenheimer-Volkoff (TOV) equations with an equation of state derived from a hydrodynamical representation of the bosonic wavefunction.
This is a natural approach for considering BEC-cores in neutron stars;
however, these models cannot reproduce zero-temperature BSs for the simple reason that the pressure of a complex scalar field depends on the scalar potential as well as the energy density.
This is problematic, as many of the interesting dynamical features of BSs are due to features particular to the scalar field.
For instance, the gradient energy term sources features such as the formation of thin shells \cite{Boskovic:2021nfs, Collodel:2022jly, Marks_2025_B, Marks_2025_CP} with an appropriate potential.
The relative scalar phase also has a significant effect on the merger dynamics and gravitational-wave observables \cite{Palenzuela:2006wp,Evstafyeva:2022bpr, Siemonsen:2023hko,Ge:2026fki}  as well the scattering of BSs~\cite{Damour_2025}.
Even in the case of BS-BH binaries, where there is no relative phase, the scalar potential has been found to suppress a tidal disruption event and thus significantly alter the gravitational-wave emission \cite{Marks:2026xvo}.
Finally, BS mergers leaving a BS remnant are associated with a gravitational \textit{afterglow} --- a long-lasting signal qualitatively distinct from the late-time emission of both BHs and neutron stars \cite{Croft:2022bxq}. 
Therefore, a thermodynamic formalism capable of preserving all these features is highly desirable.
The purpose of this paper is to provide such a formalism.

Our paper is structured as followed. In Section~\ref{selfinteractingaresuper}, we demonstrate that the usual action from which BSs are derived leads to states that can be modeled as superfluids, justifying our thermodynamic approach.
Next, in Section~\ref{relativisticsuperfluid} we describe the formalism we will use to construct BSs at finite temperature, showing that the thermodynamic equilibria of the resulting field equations produce finite-temperature generalizations of the ordinary BS structure equations.
We prescribe an explicit equation of state appropriate for promoting the so-called \textit{massive} BSs \cite{Colpi_1986}, for which the scalar potential possesses a repulsive quartic self-interaction, to finite temperature in Sec.~\ref{phononicequation}. This is obtained by modelling the system as a phononic gas in the stellar interior and as a non-interacting Boltzmann gas in the atmosphere.
Finally, in Sec.~\ref{nonrotating} we apply this formalism by computing finite-temperature corrections to non-rotating massive BSs using a relaxation algorithm.
Our results suggest that thermal effects destabilize BSs below a certain compactness that rises with the prescribed temperature, so that above a certain temperature no dynamically stable BSs with a given interaction strength exist. Throughout the article, we adopt the metric signature $(-,+,+,+)$, and work in natural units, with $c=\hbar=k_B =G =1$. 


\section{Self-interacting scalar fields are superfluid}\label{selfinteractingaresuper}

Our first step is to verify that, if a self-interacting complex scalar field $\phi$ is interpreted as the macroscopic order parameter of a low-temperature system, then the corresponding state satisfies Landau's criterion for superfluidity. To show this, we will follow Landau's original reasoning \cite[\S 23]{landau9}, adopting the standard assumption that long-wavelength excitations can be consistently described as classical fluctuations of the order parameter itself \cite[Problem of \S 30]{landau9}.

\subsection{Long-wavelength excitations are phonons}\label{longwavelengthphonons}

It is well known that the low-energy excitations of a self-interacting Bose-Einstein condensate are phonons, namely modes with dispersion relation $\omega^2=\cph^2 k^2+\mathcal{O}(k^4)$. Below, we verify this explicitly by studying small perturbations of $\phi$ around a configuration with uniform densities.

As usual, we consider a complex scalar field $\phi$ with complex conjugate $\bar{\phi}$ and Lagrangian density $\mathcal{L}=-\frac{1}{2}[\nabla^\mu \Bar{\phi} \nabla_\mu \phi+V(|\phi|^2)]$, which gives rise to the following stress-energy tensor and particle current,
\begin{equation}\label{constitutiverelations}
\begin{split}
T^{\mu \nu}={}& \nabla^{(\mu} \Bar{\phi} \nabla^{\nu)} \phi 
-\frac{1}{2}g^{\mu \nu}\left(\nabla^\alpha \Bar{\phi} \nabla_\alpha \phi+V\right) \, , \\
J^\mu ={}& \frac{i}{2}(\phi \nabla^\mu \Bar{\phi}-\Bar{\phi} \nabla^\mu \phi) \, .
\end{split}
\end{equation}
The field evolves according to the Euler-Lagrange equation (note that $V'=\frac{dV}{d|\phi|^2}$)
\begin{equation}\label{EulerLagrange}
\nabla_\mu \nabla^\mu \phi = V'\,\phi \, .
\end{equation}
Let us now focus on a solution of this equation in Minkowski spacetime (in Cartesian coordinates) for which $T^{\mu\nu}$ and $J^\mu$ are constant, corresponding to a uniform and stationary condensate. Working in the inertial reference frame where $J^\mu=(J^0,0,0,0)$, namely the frame comoving with the condensate, one finds that the field must take the form $\phi(x^\mu)=\sigma e^{-i\mu_S t}$, where the real constants $\sigma$ and $\mu_S$ satisfy $\mu^2_S=V'(\sigma^2)$.
If, then, one introduces a small perturbation $f$ by setting $\phi=\sigma e^{-i\mu_S t}(1+f)$, the linearized equation of motion reads
\begin{equation}\label{Linearized}
\partial_\mu \partial^\mu f +2i\mu_S \partial_t f =\sigma^2 V''(\sigma^2)(f+\Bar{f}) \, .
\end{equation}
Following \cite[Problem of \S 30]{landau9}, we look for plane-wave solutions of the form $f=Ae^{ikx-i\omega t}+\Bar{B} e^{-ikx+i\omega t}$. This leads to the linear algebraic system
(using the shorthand notation $V''=V''(\sigma ^2)$),
\begin{equation}
\begin{bmatrix}
\omega^2-k^2+2\mu_S \omega -\sigma^2 V'' & -\sigma^2 V'' \\
-\sigma^2 V'' & \omega^2-k^2-2\mu_S\omega -\sigma^2 V'' \\
\end{bmatrix}
\begin{bmatrix}
A \\
B
\end{bmatrix}=0 \, .
\end{equation}
Requiring the determinant of the $2\times 2$ matrix to vanish yields two branches in the excitation spectrum. One is a gapped mode, corresponding to oscillations of the amplitude of the order parameter (the so-called Higgs mode), while the other is gapless, and corresponds to phase oscillations. The latter is the Goldstone mode associated with the spontaneous breaking of the global $U(1)$ symmetry. Expanding the gapless branch for small $\omega$ and $k$, one finds the sound-type dispersion relation $\omega^2 \approx \cph^2 k^2$, with phonon speed
\begin{equation}\label{phonospeed}
\cph^2=\frac{\sigma^2 V''}{\sigma^2 V''+2\mu^2_S} \, .
\end{equation}
We see that the existence of phononic long-wavelength excitations requires the scalar field to be self-interacting: if $V(|\phi|^2)\propto |\phi|^2$, then $V''=0$ and the Bogoliubov mixing responsible for the phonon mode disappears. Furthermore, dynamical stability of the background requires $0\leq \cph\leq 1$, which implies $V''\geq 0$.

Below, we report the phonon speed for three commonly used interacting scalar-field models:
\begin{equation}\label{eq: scalar potentials}
\begin{split}
\phi^4\text{ theory:} \qquad\qquad &V=m^2 |\phi|^2 +\dfrac{\lambda}{2}|\phi|^4 \qquad\qquad\,\, \Longrightarrow \qquad \cph^2 =\dfrac{\lambda \sigma^2}{\lambda \sigma^2 +2\mu_S^2} \, ,\\
\text{Higgs theory:} \qquad\qquad &V=\dfrac{\lambda}{2}\left(|\phi|^2-\sigma_0^2\right)^2 \qquad\qquad\,\, \,\,\, \Longrightarrow \qquad \cph^2 =\dfrac{\lambda \sigma^2}{\lambda \sigma^2 +2\mu_S^2} \, ,\\
\text{Soliton theory:} \qquad\qquad &V=\dfrac{\zeta}{2}|\phi|^2\left(|\phi|^2-\frac{\sigma_0^2}{2}\right)^2 \qquad \,\,\, \Longrightarrow \qquad \cph^2 =\dfrac{\zeta\sigma^2 (3\sigma^2{-}\sigma_0^2)}{\zeta\sigma^2 (3\sigma^2{-}\sigma_0^2) +2\mu_S^2} \, .\\
\end{split}
\end{equation}
where $m$, $\lambda$, $\sigma_0$ and $\zeta$ are real constants.
In the last case, we see that the homogeneous background is dynamically unstable unless $\sigma^2>\sigma_0^2/3$.

\subsection{Landau's criterion}\label{landaucriterion}

According to Landau's original argument, whenever the excitation spectrum is phononic, the system is superfluid. In particular, at sufficiently low temperature, the condensate can flow frictionlessly with respect to its environment, provided that the relative speed does not exceed the phonon speed. Let us verify that the same conclusion follows in the present relativistic setting.

Consider again the homogeneous configuration introduced in the previous subsection, and keep working in the frame comoving with the condensate (i.e.~for which $J^\mu=(J^0,0,0,0)$). Suppose that the scalar field is brought into weak contact with a thermal reservoir, which moves with four-velocity $u^\mu=(\gamma,\gamma v,0,0)$ (with $v>0$), and has very low temperature. If $\phi$ can exchange energy (but not particles) with this reservoir, it will tend to evolve toward configurations that reduce the energy \cite{GavassinoTermometri}
\begin{equation}
U=-u^\nu p_\nu \, ,
\end{equation}
where $p^\nu$ denotes the total four-momentum the scalar field. Hence, the homogeneous flow becomes unstable to interactions with the bath (and the condensate experiences friction through the spontaneous production of excitations) if and only if the perturbation $f$ introduced earlier can decrease $U$. Conversely, the flow is frictionless, and the system is therefore superfluid, if $\Delta U\ge 0$ for every sufficiently small perturbation $f$ that conserves the particle number $N$.

Using $u^\mu=(\gamma,\gamma v,0,0)$, we obtain
$\Delta U/\gamma=
\Delta p^0
-
v\,\Delta p^1$.
Without loss of generality 
, we may restrict attention to perturbations carrying momentum in the same direction as the reservoir's motion, i.e. $\Delta p^1>0$. The absence of friction then requires
$v\leq 
\Delta p^0/\Delta p^1$ (i.e., Landau's criterion of superfluidity \cite[\S 23]{landau9})
for every admissible perturbation $f$. Since the conserved quantities are given by $p^\mu=\int T^{0\mu} d^3x$ and $N=\int J^{0} d^3x$, this condition explicitly reads
\begin{equation}\label{LandauCrit}
v\leq 
\min_{\Delta N=0} \,\,
\dfrac{\Delta\!\displaystyle\int T^{00} d^3x}
{\Delta\!\displaystyle\int T^{01} d^3x}\equiv 
\min_{\Delta N=0} \, \,
\dfrac{\Delta\!\displaystyle\int (T^{00}-\mu_S J^0) d^3x}
{\Delta\!\displaystyle\int T^{01} d^3x} \, .
\end{equation}
In writing \eqref{LandauCrit}, we used the fact that, since we restrict attention to perturbations with $\Delta N=0$, we have the trivial identity $\Delta p^0=\Delta(p^0-\mu_S N)$ (treating $\mu_S$ as constant). However, subtracting this term is convenient because, when we expand the integrand in powers of $f$, the first-order contribution to $-\mu_S\Delta J^0$ perfectly cancels the first-order contribution to $\Delta T^{00}$, leaving us with a ratio of quadratic forms. Specifically, using the constitutive relations \eqref{constitutiverelations}, and assuming that the fluctuation $f$ depends only on $t$ and $x$, we find that
\begin{equation}\label{Landau2}
v\leq
\min_{f}
\dfrac{\displaystyle\int\left[|\partial_t f|^2+|\partial_x f|^2+\frac{1}{2}\sigma^2 V'' |f+\Bar{f}|^2\right]dx}
{\displaystyle\int\left[i\mu_S (f\partial_x \Bar{f}-\Bar{f}\partial_x f)-\partial_t \Bar{f} \partial_x f-\partial_t f \partial_x \Bar{f}\,\right]dx} \, .
\end{equation}
Let us specialize the search for the minimum to long-wavelength right-moving phonons. We therefore assume that $\partial_t=-\cph\partial_x+\mathcal{O}(\partial^2)$, and neglect all third-order derivative terms in \eqref{Landau2}. Writing $f=f_R+if_I$ (with $f_{R,I}$ real), the linearized equation of motion \eqref{Linearized} gives
\begin{equation}\label{longrelation}
f_R=\frac{\cph\mu_S}{\sigma^2 V''}\partial_x f_I+\mathcal{O}(\partial^2) \, .
\end{equation}
Substituting this relation into \eqref{Landau2} and keeping only the leading derivative contributions, the numerator and denominator become proportional, and the inequality reduces to
\begin{equation}\label{landaucritOnsoundspedd}
v\leq \cph \, .
\end{equation}
This shows that the condensate is stable against the spontaneous formation of low-energy phonons if and only if its speed relative to the environment does not exceed the phonon speed. Indeed, we prove in Appendix \ref{appAAA} that the inequality $v\leq\cph$ (together with $0\leq\cph\leq 1$) guarantees stability of the flow against all types of excitations that can be described as classical fluctuations of the scalar field. Hence, within this scalar-field description, $\cph$ plays the role of Landau's critical velocity, just as it does in the non-relativistic Gross-Pitaevskii theory, justifying our claim that BSs are generically superfluid.

\subsection{The normal density}\label{phononormalLLe}

Having established that self-interacting complex scalar fields satisfy Landau's criterion for superfluidity, we now compute their normal density at finite temperature, following the same reasoning as in \cite[\S 22--23]{landau9}.

We showed earlier that a long-wavelength phononic fluctuation $f$ carrying momentum $\Delta p^j$ has energy $\Delta p^0=\cph \Delta p$, measured in the rest frame of the unperturbed condensate. Upon quantization, the field $f$ therefore describes a bosonic system with excitation spectrum $\varepsilon=\cph p$. In the presence of a heat bath with four-velocity $u^\mu=(\gamma,\gamma v,0,0)$ and temperature $T$, the equilibrium density matrix for these excitations is proportional to $e^{u^\mu \hat p_\mu/T}$. The corresponding equilibrium occupation number for a single-phonon state with momentum $p^j$ is therefore
\begin{equation}\label{fff}
\mathfrak f(p^j)=\frac{1}{e^{\gamma(\cph p-vp^1)/T}-1}.
\end{equation}
The total four-momentum carried by this thermal gas of phonons in a volume $V$ is therefore
\begin{equation}\label{kineticDeltapmu}
\begin{split}
\Delta p^0 &=\int \frac{V\,d^3p}{(2\pi)^3}\,\mathfrak f\,\cph p
=V\frac{\pi^2T^4}{30\gamma^4 \cph^3}
\frac{1+\frac{v^2}{3\cph^2}}{\left(1-\frac{v^2}{\cph^2}\right)^3},\\
\Delta p^1 &=\int \frac{V\,d^3p}{(2\pi)^3}\,\mathfrak f\,p^1
=V\frac{2\pi^2T^4}{45 \gamma^4 \cph^5}
\frac{v}{\left(1-\frac{v^2}{\cph^2}\right)^3},
\end{split}
\end{equation}
while $\Delta p^2=\Delta p^3=0$ by symmetry. These expressions coincide with the Newtonian result up to the Lorentz factors $\gamma$. Their divergence as $v^2\to\cph^2$ reflects the fact that the flow approaches the critical velocity, so that phonons tend to accumulate spontaneously.

Following \cite[\S 23]{landau9}, we define the normal density as
\begin{equation}\label{rhoNN}
\rho_N\equiv \dfrac{\Delta p^1}{Vv}=\frac{2\pi^2T^4}{45\gamma^4 \cph^5} \left(1-\frac{v^2}{\cph^2}\right)^{-3} \, ,    
\end{equation}
which coincides with the well-known result of the Newtonian theory at small $v$. Note that, in relativity, $\rho_N$ should be interpreted as a density of mass-energy, and not just of rest mass. In Appendix~\ref{optimism}, we show that the normal particle density (as measured in the superfluid rest frame) is
\(n_N=(1-\cph^2)\rho_N/\mu_S\). In the Newtonian limit, this reduces to the expected relation
\(
n_N=\rho_N/m,
\)
since $\mu_S\rightarrow m$ ($=$ ``rest mass'') and $\cph^2\ll1$.

\subsection{Entropy four-current}\label{entropyFourFlow}

Another quantity that can be computed explicitly within our kinetic theory of phonons is the entropy four-current. Its time component is the entropy per unit volume associated with the distribution \eqref{fff}, which can be calculated following \cite[\S 55]{landau5}. The spatial components define the entropy flux and are obtained by integrating over phonon phase space the entropy carried by each mode multiplied by its propagation velocity \cite[\S I.1.c]{Groot1980RelativisticKT}. Explicitly,
\begin{equation}
s^\mu =
\int \frac{d^3p}{(2\pi)^3}
\begin{bmatrix}
1 \\
\cph p^j/p
\end{bmatrix}
\left[(1+\mathfrak f)\ln(1+\mathfrak f)-\mathfrak f\ln\mathfrak f\right].
\end{equation}
Evaluating the integral, we recover the well-known result that in a superfluid the entropy comoves with the heat bath,
\(
s^\mu=s u^\mu,
\)
which is another way of saying that the superflow carries no entropy \cite[\S 139]{landau6}. The scalar $s$ is the entropy density measured in the rest frame of the environment, and is given by
\begin{equation}\label{entropons}
s=\frac{2\pi^2 T^3}{45\gamma^4\cph^3}
\left(1-\frac{v^2}{\cph^2}\right)^{-2}.
\end{equation}
In the limit $v\to0$, we again recover the Newtonian result.

Finally, we note that the expressions \eqref{rhoNN} and \eqref{entropons} agree with those obtained in \cite{cool1995}, where the same quantities were derived using a purely thermodynamic approach.

\section{Relativistic superfluid hydrodynamics} \label{relativisticsuperfluid}

We now turn to the question of how to model the structure and evolution of a boson star at finite temperature.

At first sight, it may seem natural to adopt a relativistic version of Landau's two-fluid model \cite{landau6,khalatnikov_book,Carter_starting_point,Son2001,Gusakov:2016eom,Termo,GavassinoKhalatnikov2022}. Unfortunately, this approach is not suitable in the present context. In the low-temperature limit, the two-fluid model reduces to a barotropic perfect fluid rather than to a complex scalar field.
As a consequence, the boson star would effectively behave as an ordinary fluid star, whose equilibrium structure is described by the Tolman-Oppenheimer-Volkoff equations (see e.g.~Refs.~\cite{Chavanis:2011cz,Latifah:2014ima, Angulo:2022gpj, Aswathi:2023zzn}). The main limitation of the two-fluid model here is that it neglects the stress-energy contributions arising from gradients of the \textit{magnitude} of the order parameter $\phi$, retaining only those associated with gradients of its \textit{phase}. By contrast, boson stars rely crucially on these additional contributions to stabilize their structure.

For this reason, we adopt a more recent hydrodynamic framework \cite{Mitra:2020hbj,Buza:2024jxe}, in which the normal component (i.e. the gas of excitations) retains a fluid-like description, while the order parameter $\phi$ is treated as a fully dynamical complex scalar field, including all of its stress-energy contributions. This relativistic Gross-Pitaevskii-type effective theory reduces to ordinary scalar-field theory in the zero-temperature limit and has been shown \cite{GavassinoSolovievCriticalSurfaces:2025zmy} to accurately capture the structure of vortex cores and boundary layers, making it a natural tool for modeling superfluid systems.

In this section, we briefly review the basics of the formalism, and determine its equation of state.

\subsection{Constitutive relations}

The degrees of freedom of the theory are $\{u^\mu(x^\alpha),T(x^\alpha),\mu(x^\alpha),\sigma(x^\alpha),\psi(x^\alpha)\}$, representing the flow velocity of the normal component (i.e. the reference frame in which the excitations follow a thermal distribution), the temperature (of that distribution), the chemical potential, the condensate amplitude and the condensate phase ($\phi=\sigma e^{i\psi}$), respectively. These should be regarded as five independent dynamical fields.
Defining $X=\nabla_\mu \sigma\, \nabla^\mu \sigma$ and $\Xi=\nabla_\mu \psi \nabla^\mu \psi$, the microscopic information about the system is assumed to be encoded in an equation of state for the pressure,
$P=P(T,\mu,\sigma^2,X,\Xi)$.\footnote{Note that the flow velocity does not enter the pressure explicitly. This is due to the fact that in equilibrium $u^\mu$ enters only through the temperature (via the normalization of the Killing vector) or through the Josephson constraint. Dissipative effects will introduce additional dependence on $u^\mu$ and its derivatives.} Its differential \textit{defines} the entropy density $s$, the normal density $n$, and three additional quantities $F,Y$, and $\Upsilon$ via
\begin{equation}\label{differentialdP}
dP=sdT +nd\mu +\tfrac{1}{2} F\,d(\sigma^2)-\tfrac{1}{2}Y\, dX-\tfrac{1}{2}\Upsilon\, d\Xi \, .
\end{equation}
The pressure $P$ is then used as the Lagrangian density in a hydrodynamic variational principle \cite{Jensen:2012jh}. From this, one obtains the following constitutive relations for the stress-energy tensor, particle current, and entropy current \cite{Mitra:2020hbj,Buza:2024jxe}:
\begin{equation}\label{ConstiotutiveFiniteTemperature}
\begin{split}
T^{\mu \nu} &=(Ts+\mu n)u^\mu u^\nu+Pg^{\mu \nu} +Y \nabla^{\mu} \sigma\, \nabla^{\nu} \sigma+\Upsilon \nabla^{\mu} \psi\, \nabla^{\nu} \psi  \, , \\
J^\mu &=n u^\mu + \Upsilon\nabla^\mu \psi\, , \\
s^\mu &= s u^\mu \, .
\end{split}
\end{equation}
In what follows, we will not rederive these expressions, but simply take them as given. Nevertheless, we immediately recognize in the above expressions the usual decomposition into normal and superfluid contributions. The terms involving $u^\mu$ represent the normal part of the flow (see section \ref{entropyFourFlow}), while the terms involving gradients of $\psi$ correspond to the superfluid part. In the zero-temperature limit, the normal component disappears (i.e., $n=s=0$), and the current and stress-energy tensor are determined entirely by $\phi$ and its gradients. If $Y=1$ and $\Upsilon=\sigma^2$, we recover the complex scalar field theory \eqref{constitutiverelations} with $P = \mathcal{L}$ (the scalar-field Lagrangian).

\subsection{Equations of motion}

The non-dissipative field equations of the system may be derived from the same action principle that yields \eqref{ConstiotutiveFiniteTemperature}. However, a thermodynamically consistent dissipative extension can be constructed by directly imposing conservation of energy-momentum, $\nabla_\mu T^{\mu\nu}=0$, and particle number, $\nabla_\mu J^\mu=0$, together with the second law of thermodynamics, $\nabla_\mu s^\mu\geq 0$. This naturally leads us to the following equations of motion (one for every field $u^\mu$, $T$, $\mu$, $\sigma$, $\psi$):
\begin{equation}\label{EoMs}
\begin{split}
& (Ts+\mu n)u^\mu \nabla_\mu u^\alpha = -(g^{\alpha\mu}+u^\alpha u^\mu)\left[s\nabla_\mu T+n\nabla_\mu \mu+\theta_1 (u^\nu \nabla_\nu \psi{+}\mu)\nabla_\mu \psi +\theta_2 (u^\nu \nabla_\nu \sigma)\nabla_\mu \sigma\right] \, ,\\
& T\nabla_\mu (s u^\mu)=\theta_1 (u^\nu \nabla_\nu \psi {+}\mu)^2+\theta_2(u^\nu \nabla_\nu \sigma)^2\geq 0 \, , \\
& \nabla_\mu (n u^\mu)=-\theta_1 (u^\nu \nabla_\nu \psi {+}\mu)  \, , \\
& \nabla_\mu (\Upsilon \nabla^\mu\psi)=\theta_1 (u^\nu \nabla_\nu \psi {+}\mu)  \, , \\
& \nabla_\mu (Y\nabla^\mu \sigma)+F\sigma =\theta_2 u^\nu \nabla_\nu \sigma\, ,
\end{split}
\end{equation}
where $\theta_i(T,\mu,\sigma^2,X,\Xi)\geq 0$ are two dissipative transport coefficients.
In the limit $\theta_i \rightarrow 0$, the first three equations reduce to the Euler equations for the normal component, while the last two become the nonlinear Klein-Gordon equation for the condensate. For $\theta_1\neq0$, the normal and superfluid parts of the current $J^\mu$ are no longer separately conserved, which also leads to momentum exchange between the two components (exactly the same happens in Landau's two-fluid model \cite{carter92}). The corresponding source terms
are proportional to $u^\nu \nabla_\nu \psi+\mu$, meaning that these dissipative corrections vanish if the Josephson relation $u^\nu \nabla_\nu \arg(\phi)=-\mu$ holds \cite{Son2001}. The coefficient $\theta_2$, instead, is responsible for the relaxation of the condensate magnitude to its equilibrium value.

\vspace{-0.1cm}
\subsection{Thermodynamic equilibria}
\vspace{-0.1cm}

Among the solutions of the field equations \eqref{EoMs}, a particularly relevant subset consists of the thermodynamic equilibrium states, which describe unperturbed boson stars. By definition, these are stationary configurations that maximize the entropy at fixed values of the conserved charges (particle number, energy, angular momentum, \emph{etc}.), and are thus reversible. To determine them explicitly, one fixes a stationary spacetime metric endowed with a family of Killing vectors $\mathcal{K}_a^\nu$, and requires that the thermodynamic functional
\begin{equation}\label{ThermodynamicFunctionakl}
\Phi=\int \left(s^\mu+\alpha_\star J^\mu+\beta_{\star}^{\nu} T^{\mu}{}_{\nu}\right)d^3\Sigma_\mu
\end{equation}
be stationary under first-order variations, at fixed metric. Here, $\beta_{\star}^{\nu}=\sum_a \alpha_\star^a \mathcal{K}_a^\nu$ is a composite Killing vector, while $\alpha_\star$ and $\alpha_\star^a$ are Lagrange multipliers, constant throughout spacetime. In Appendix \ref{appBBB}, we explicitly verify that this procedure yields the following equilibrium conditions\footnote{Note that, while the magnitude of the condensate $\sigma$ is observable, the phase $\psi$ is not, due to the $U(1)$ symmetry $\phi \mapsto \phi e^{iC}$, with $C$ constant. Hence, the stationarity requirement $\mathfrak{L}_{u/T}\, \text{observables} = 0$ is compatible with the Josephson relation $u^\nu \nabla_\nu \psi=-\mu$.}:
\vspace{-0.1cm}
\begin{equation}\label{equilibriuzzo}
\begin{split}
\text{Tolman law:}\qquad\qquad &\dfrac{u^\nu}{T} = \text{Killing vector} \, , \\
\text{Klein law:}\qquad\qquad &\dfrac{\mu}{T} = \text{constant} \, , \\
\text{Stationarity:} \qquad\qquad &\mathfrak{L}_{u/T}\, \text{observables} = 0 \, , \\
\text{Josephson relation:}\qquad\qquad &u^\nu \nabla_\nu \psi=-\mu \, , \\
\text{Particle conservation:}\qquad\qquad &\nabla_\mu (\Upsilon \nabla^\mu\psi)=0 \, , \\
\text{Klein-Gordon equation:}\qquad\qquad &\nabla_\mu (Y\nabla^\mu \sigma)+F\sigma=0 \, .
\end{split}
\end{equation}
These equilibrium conditions automatically imply that all the equations of motion \eqref{EoMs} are fulfilled. Indeed, all terms $\propto \theta_i$ vanish, and stationarity implies $u^\mu \nabla_\mu s=u^\mu \nabla_\mu n=0$. This combined with $\nabla_\mu u^\mu=0$, which follows from the Killing condition, yields $\nabla_\mu (su^\mu)=\nabla_\mu(nu^\mu)=0$. Furthermore, the Killing condition $\nabla_\mu (u_\nu/T)+\nabla_\nu(u_\mu/T)=0$ implies $Tu^\mu \nabla_\mu u^\nu=-(g^{\nu\mu}+u^\nu u^\mu)\nabla_\mu T$.
Using Klein's law, one similarly finds $\mu u^\mu \nabla_\mu u^\nu=-(g^{\nu\mu}+u^\nu u^\mu)\nabla_\mu \mu$.
Combining these two relations, one recovers the Euler equation, namely the first line of \eqref{EoMs}.

\vspace{-0.4cm}
\section{The phononic equation of state} \label{phononicequation}
\vspace{-0.3cm}

In this section, we determine the function $P(T,\mu,\sigma^2,X,\Xi)$ from microphysics, under the assumption that the quantum excitations of the system are phononic (see section \ref{phononormalLLe}). 
For a macroscopic description of this kind to apply, one needs to assume that the thermal phonons belong to the long-wavelength sector of the microscopic theory discussed in section \ref{longwavelengthphonons}. In our units, this corresponds to 
\(
 T \ll \mu.
\)
This condition also ensures that the phonons behave as a quasi-non-interacting gas.
Later, we will see that the thermal corrections of interest occur when $T$ is 2-3 orders of magnitude smaller than $\mu$. 
Strictly speaking, the formal justification for our approach to the equation of state also assumes that the thermal phonons lie in the geometric-optics regime with respect to the macroscopic condensate, meaning that $\frac{1}{L} \ll T$ where $L$ is the characteristic length scale over which the background condensate varies.
However, sufficiently compact BSs have $1/L \sim \mu$, so this hierarchy of scales cannot always be consistently fulfilled. In practice, this is not a major problem for us since, as we shall see, finite-temperature corrections always become important in the low-compactness limit, where geometric optics is applicable.
For the purposes of this work we will continue to use the same equation of state in the regime of compact BSs as a first approximation that we expect to still capture the essential physical features of the problem, although we note that a model that is more faithfully derived from microphysics in this regime would be an interesting target for future work.

\vspace{-0.3cm}
\subsection{The formula for the pressure}
\vspace{-0.3cm}

It is natural to decompose the pressure as
\(
P = \mathcal{L} + P_{\mathrm{th}},
\)
where \(\mathcal{L}\) denotes the zero-temperature Lagrangian density of the scalar field, while \(P_{\mathrm{th}}\) accounts for the thermal contribution of the phonon gas. To determine $P_{\text{th}}(T,\mu,\sigma^2,X,\Xi)$, we must first identify the phonon speed $\cph$ for non-uniform condensates. To this end, we consider a solution $\phi_{\mathrm{tot}}$ of the zero-temperature equation \eqref{EulerLagrange}, which can be decomposed as $\phi_{\mathrm{tot}}=\phi(1{+}f)$, where $\phi$ is a slowly varying (in the sense that $\nabla |\phi|^2 \sim |\phi|^2/L$) background solution of \eqref{EulerLagrange}, and $f$ is a small short-wavelength perturbation.
Expanding to linear order in $f$, we obtain
\(
\nabla_\mu \nabla^\mu f
+2\frac{\nabla^\mu \phi}{\phi}\nabla_\mu f
=
|\phi|^2 V''(|\phi|^2)(f+\Bar{f}) .
\)
Locally, this equation coincides with \eqref{Linearized}, provided we make the identification \(\mu_S^2 \mapsto -\Xi.
\)
Substituting this into \eqref{phonospeed}, we obtain
\begin{equation}\label{phonospeedBetter}
\cph^2(\sigma^2,\Xi)
=
\frac{\sigma^2 V''(\sigma^2)}
{\sigma^2 V''(\sigma^2)-2\Xi}.
\end{equation}
With this dependence of $\cph$ on the primary fields in mind, we posit the following equations of state:
\begin{equation}\label{Pthermal}
P(T,\mu,\sigma^2,X,\Xi)
=
-\frac{1}{2}\left[X+\sigma^2 \Xi + V(\sigma^2)\right]
+
\frac{\pi^2 c_{\mathrm{ph}} T^4}{90}
\left[
1+(1-c_{\mathrm{ph}}^2)\frac{\mu^2}{\Xi}
\right]^{-2} \, ,
\end{equation}
The consistency of \eqref{Pthermal} can be verified by considering the uniform equilibrium configurations introduced in section \ref{phononormalLLe}, characterized by \(u^\nu=(\gamma,\gamma v,0,0)\) and \(\nabla^\nu\psi=(\mu_S,0,0,0)\). In this case, the Josephson relation implies \(\mu^2/\Xi=-\gamma^2\). Substituting into \eqref{Pthermal}, the thermal contribution reduces to
\begin{equation}
P_{\mathrm{th}}
=
\frac{\pi^2 T^4}{90\,\gamma^4 c_{\mathrm{ph}}^3}
\left(1-\frac{v^2}{c_{\mathrm{ph}}^2}\right)^{-2} \, ,
\end{equation}
which coincides with the standard expression for the pressure of a relativistic phonon gas in motion \cite{cool1995}\footnote{Note that this equation of state is expected to be reliable only sufficiently close to Josephson equilibrium (i.e., when $u^\nu\nabla_\nu\psi\simeq-\mu$). For larger deviations, the phonon distribution cannot be inferred from equilibrium thermodynamics alone, and a microscopic kinetic treatment would be needed to determine whether it remains thermal. This is of no concern for us, since our analysis is restricted to boson stars in equilibrium.}.

\vspace{-0.3cm}
\subsection{Normal densities}
\vspace{-0.3cm}

A key consistency requirement is that the equation of state \eqref{Pthermal} reproduces the entropy and normal densities predicted by kinetic theory (see sections \ref{phononormalLLe} and \ref{entropyFourFlow}). Applying the differential \eqref{differentialdP} to \eqref{Pthermal}, we obtain the relevant thermodynamic densities, which we then evaluate in the uniform equilibrium states discussed in section \ref{phononormalLLe}:
\begin{equation}\label{thermodynamicquantities}
\begin{split}
s &= \dfrac{2\pi^2\cph T^3}{45} \left[1+(1{-}\cph^2)\dfrac{\mu^2}{\Xi} \right]^{-2} \mapsto \dfrac{2\pi^2 T^3}{45\gamma^4 \cph^3} \left(1-\dfrac{v^2}{\cph^2} \right)^{-2}  \, , \\
n &= \dfrac{2\pi^2\cph T^4}{45} \left[1+(1{-}\cph^2)\dfrac{\mu^2}{\Xi} \right]^{-3} (\cph^2{-}1)\dfrac{\mu}{\Xi}\mapsto \dfrac{2\pi^2 T^4}{45\gamma^4 \cph^5 \mu} \left(1-\dfrac{v^2}{\cph^2} \right)^{-3} (1{-}\cph^2) \, , \\
Ts\,{+}\,\mu n &= \dfrac{2\pi^2\cph T^4}{45}  \left[1+(1{-}\cph^2)\dfrac{\mu^2}{\Xi} \right]^{-3} \mapsto \dfrac{2\pi^2 T^4}{45\gamma^6 \cph^5}  \left(1-\dfrac{v^2}{\cph^2} \right)^{-3} \, . \\
\end{split}
\end{equation}
The entropy density $s$ immediately agrees with \eqref{entropons}. From \eqref{ConstiotutiveFiniteTemperature}, we see that the normal energy and particle densities (as measured in the superfluid rest frame) correspond to $\rho_N=(Ts+\mu n)\gamma^2$ and $n_N=n\gamma$ within the hydrodynamic model. It then follows that the above expressions reproduce \eqref{rhoNN}, and are also consistent with the relation derived in Appendix~\ref{optimism},
\(
n_N=\frac{\gamma}{\mu}(1-\cph^2)\rho_N
\)
(recall: $\mu=\gamma\mu_S$).

\subsection{Thermal corrections to the energy density}

As a final consistency check, we verify that the kinetic-theory prediction for the energy density variation \eqref{kineticDeltapmu} is correctly reproduced. In particular, we must show that, upon turning on a small temperature at fixed total particle density $J^0$, the corresponding variation of the energy density satisfies $\Delta T^{00} = \Delta p^0 / V$. A direct evaluation of $\Delta T^{00}$ from equations \eqref{ConstiotutiveFiniteTemperature} and \eqref{thermodynamicquantities} is cumbersome, since in equilibrium the variables $\mu$ and $\sigma$ are implicit functions of $T$ and $J^0$. However, the problem simplifies considerably in the limit $v \to 0$. In fact, restricting the differential \eqref{differentialdP} to homogeneous equilibrium configurations with $\nabla_\mu \sigma = 0$, $F = 0$ (which follows from \eqref{equilibriuzzo}), and $\Xi = -\mu^2$, one recovers the usual Gibbs-Duhem relation $dP = s\,dT + J^0\,d\mu$. Using this, the differential of the energy density reduces to $dT^{00} = T\,ds + \mu\,dJ^0$, so that, at fixed $J^0$, one has simply $dT^{00} = T\,ds$. Using \eqref{thermodynamicquantities}, we obtain
\begin{equation}
dT^{00} = \frac{2\pi^2 T^3}{15\,c_{\rm ph}^3}\left(1 - \frac{T}{c_{\rm ph}} \frac{\partial c_{\rm ph}}{\partial T}\Big|_{J^0}\right)dT.
\end{equation}
Since the temperature dependence of $c_{\rm ph}$ at fixed $J^0$ arises only at order $T^4$, the second term contributes at higher order and can be consistently neglected within the phonon approximation. Integrating from $T=0$ to $T$, and treating $c_{\rm ph}$ as constant at leading order, we obtain
\begin{equation}
\Delta T^{00} = \frac{\pi^2 T^4}{30\,c_{\rm ph}^3} + \mathcal{O}(T^8),
\end{equation}
in agreement with equation \eqref{kineticDeltapmu} (for $v=0$).

\section{Finite-temperature non-rotating boson stars} \label{nonrotating}

In this section, we derive and numerically solve the structure equations of spherically symmetric boson stars in full thermodynamic equilibrium at finite temperature. These configurations are static solutions of \eqref{equilibriuzzo}, coupled to Einstein's equations. In this work, we focus on the $\phi^4$ theory in Eq.~\eqref{eq: scalar potentials} for the scalar potential. We use the scale-invariant interaction strength $\hat\lambda = \lambda / m^2$ for convenience, as the scalar mass $m$ is a simple scale parameter.

\subsection{Equilibrium metric and condensate ansatz}

We consider a spherically symmetric static spacetime, whose metric, expressed in polar-areal coordinates, reads
\begin{equation}
    d s^2 = g_{\mu\nu}dx^{\mu}dx^{\nu}= -\alpha(r)^2 d t^2 + X_s(r)^2 d r^2 + r^2 d \Omega^2,
\end{equation}
where $\alpha(r)$ is the lapse function. Since the fluid is non-rotating, the normal flow velocity is $u^\mu = (1/\alpha, 0, 0, 0)$ in these coordinates. The Killing condition for $u^\mu/T$ then implies that the redshifted temperature $T_\infty \equiv \alpha T$ is constant throughout the star. Similarly, the Klein law implies that the redshifted chemical potential $\mu_\infty \equiv \alpha \mu$ is also constant.

Let us now determine the spacetime dependence of $\psi$. By spherical symmetry and the Josephson relation, we have $\nabla_\mu \psi = (-\mu_\infty, \partial_r \psi, 0, 0)$. Substituting this into the particle conservation equation yields $\partial_r ( \sqrt{-g}\, \Upsilon\, g^{rr} \partial_r \psi ) = 0$.
Imposing the absence of particle flux at infinity $ 0 = J^r\big|_{\infty} = \Upsilon \partial^r \psi \big|_{\infty}$, we conclude that $\partial_r \psi = 0$ everywhere, so that $\psi = -\mu_\infty t$. Therefore, the condensate takes the form
\begin{equation}
    \phi(t,r) = \sigma(r) e^{-i \mu_\infty t}.
\end{equation}
This is precisely the standard ansatz for zero-temperature boson stars, with the only difference that the oscillation frequency is now interpreted as the redshifted chemical potential.

\subsection{Structure equations}
The set of equations characterizing equilibrium, spherically symmetric BSs at finite temperature in our model is thus given by,
\begin{equation}
\begin{split}
    \partial_r\sigma = \, & X_s\eta, \\
    \partial_r\eta = \, & -\frac{2\eta}{r} - \eta\frac{\partial_r\alpha}\alpha - X_s \sigma F, \\
    \frac{\partial_r \alpha}{\alpha} = \, & \frac{X_s^2 - 1}{2r} + 4\pi rX_s^2\left(\eta^2 + P \right), \\
    \frac{\partial_r X_s}{X_s} = \, & \frac{1 - X_s^2}{2r} + 4\pi rX_s^2\left( \mu^2\Upsilon + \mu n + sT - P \right). \label{eq:ODE_system}
\end{split}
\end{equation}
For $T = 0$, these reduce to the standard boson-star structure equations, as used in e.g. Ref.~\cite{Marks_2025_B}.


\subsection{Practical equation of state}
While the equation of state~\eqref{Pthermal} faithfully captures the behaviour of a phonon gas at finite temperature, it suffers a pathology in that $P$ diverges in the limit of small condensate amplitude $\sigma$.
Since BS solutions have $\sigma \rightarrow 0$ in the asymptotic region, this inevitably leads to a blow-up of the thermal pressure at large radii. Physically, this blow-up signals that finite-temperature BSs transition from the superfluid to the normal phase near the surface. Here, we will not model the second-order transition in detail, but simply construct a crossover equation of state, i.e. a thermal pressure that interpolates between the phononic gas and a free boson gas\footnote{Strictly speaking, the free boson gas should be expressed in terms of a Bose distribution, where states with energy below the chemical potential are not available for thermal excitations. The resulting equation of state, however, would be considerably more involved. The present Boltzmann approximation provides a simpler, phenomenological alternative.}:
\begin{equation}\label{eq:magic_equation of state}
\begin{split}
\text{Phonon equation of state:}\qquad \qquad P_\text{ph} &= \frac{\pi^2 c_{\mathrm{ph}} T^4}{90}
\left[
1+(1-c_{\mathrm{ph}}^2)\frac{\mu^2}{\Xi}
\right]^{-2} \, , \\
\text{Free gas equation of state:}\qquad \qquad P_\text{gas} &= \left(\dfrac{m}{2\pi} \right)^{3/2} T^{5/2} e^{(\mu-m)/T}, \\
\text{Smooth interpolation:}\qquad \qquad P &= -\frac{1}{2}\left[X+\sigma^2 \Xi + V(\sigma^2)\right]+ \left(P_\text{ph}^{-q}+P_\text{gas}^{-q}\right)^{-1/q} \, , \\
\end{split}
\end{equation}
where $q$ is a free parameter controlling the sharpness of the transition between interior and asymptotic regions.
In the BS interior $\mu-m\gg T$, and therefore $P_\text{gas}\gg P_\text{ph}$, giving $P_\text{th}\approx P_\text{ph}$. On the other hand, at large radii $c_\text{ph}$ tends to zero, and thus $P_\text{ph}\gg P_\text{gas}$, giving $P_\text{th}\approx P_\text{gas}$.

Note that the 
Lagrangian $\mathcal{L}$ of the condensate is present also when $P_\text{th}\approx P_\text{gas}$, i.e. in the normal phase. This is due to the fact that, since the system is non-uniform, $\sigma(r)$ relaxes to zero over a finite lengthscale, so a small (but non-zero) $\sigma $ still remains also at large radii, where the local thermodynamic conditions $(T,\mu)$ would fall within the normal phase in homogeneous systems. 

\subsection{Relaxation Method}
Computing BSs by the commonly used shooting algorithm (see e.g.\ Ref.~\cite{Evstafyeva:2023kfg}) turns out to be numerically problematic: when integrating outwards, $\sigma$ can suddenly recoil at small values instead of changing sign when $\mu_\infty$ is close to its ground state value, frustrating attempts to finetune $\mu_\infty$ by counting zero crossings.
To deal with this, we instead solve the system~\eqref{eq:ODE_system} with a relaxation algorithm as follows.
First, we construct a BS at $T = 0$ by shooting in the usual manner, which will serve as the seed profile.
We then promote $\mu_\infty$ to a grid variable $\omega$, which should be constant for a physical solution.
We therefore impose that its Laplacian should be zero,
\begin{equation}
    \Delta \omega = \partial_{r}\partial_r\omega + \left( \frac 2r + \frac{\partial_r\alpha}\alpha - \frac{\partial_r X}X  \right)\partial_r\omega = 0.
\end{equation}
We now move onto a compactified grid in $\bar r = r / (r + 1)$, so that boundary conditions can be directly enforced at $\bar r = 0$ ($r = 0$) and $\bar r = 1$ ($r \rightarrow \infty$), respectively. In particular, the desired frequency $\mu_\infty$ is enforced at $\bar r = 1$.
Our complete set of boundary conditions is thus given by
\begin{equation}
\begin{split}
\alpha\vert _{\bar r = 1} = X\vert _{\bar r = 1} = 1, \quad \sigma\vert _{\bar r = 1} = \eta\vert _{\bar r = 1} = 0, \quad \omega\vert _{\bar r = 1} = \mu_\infty \\
\partial_r\alpha\vert  _{\bar r = 0} = \partial_rX \vert _{\bar r = 0} = \partial_r\sigma\vert  _{\bar r = 0} = \partial_r\omega \vert _{\bar r = 0} = 0.
\end{split}
\end{equation}
We now use a Newton-Raphson-type relaxation scheme with fourth-order-accurate finite differencing at every stage to obtain models at finite temperature. 
We first increment $T_\infty$ by a fixed amount $\delta T$ at each iteration until we have reached the target temperature, using each model as the seed for its successor in the relaxation scheme.
Typically we find $\delta T \sim 10^{-4}$ is sufficiently small.
Once a model with the desired temperature has been constructed, we switch to incrementing the frequency $\mu_\infty$ at each step to construct BS families at finite temperature. Unless otherwise indicated, all models have been constructed using 450 equally-spaced gridpoints in $\bar r$. We briefly discuss the convergence of our code in Appendix~\ref{convergence_app}, showing that this is well within the convergent regime even for models with significant thermal corrections.

A minor complication is that BS families are not single-valued functions of $\mu_\infty$.
To follow a family through an extremum in $\mu_\infty$, we simply exploit the fact that we can shoot for zero-temperature models, extrapolating for the central amplitude $\sigma(0)$ on the other side of the extremum and constructing a zero-temperature BS there, then incrementing $T_\infty$ by relaxation once again before continuing to step through $\mu_\infty$ in the opposite direction.
Since all BSs beyond the first extremum in $\mu_\infty$ are unstable even in the zero-temperature case, these models are of limited interest anyway.
We also define the BS radius $R$ as the areal radius enclosing $99\%$ of the aspect mass.

\subsection{Results for the interpolated equation of state}

\begin{figure}
    \includegraphics[width=\linewidth]{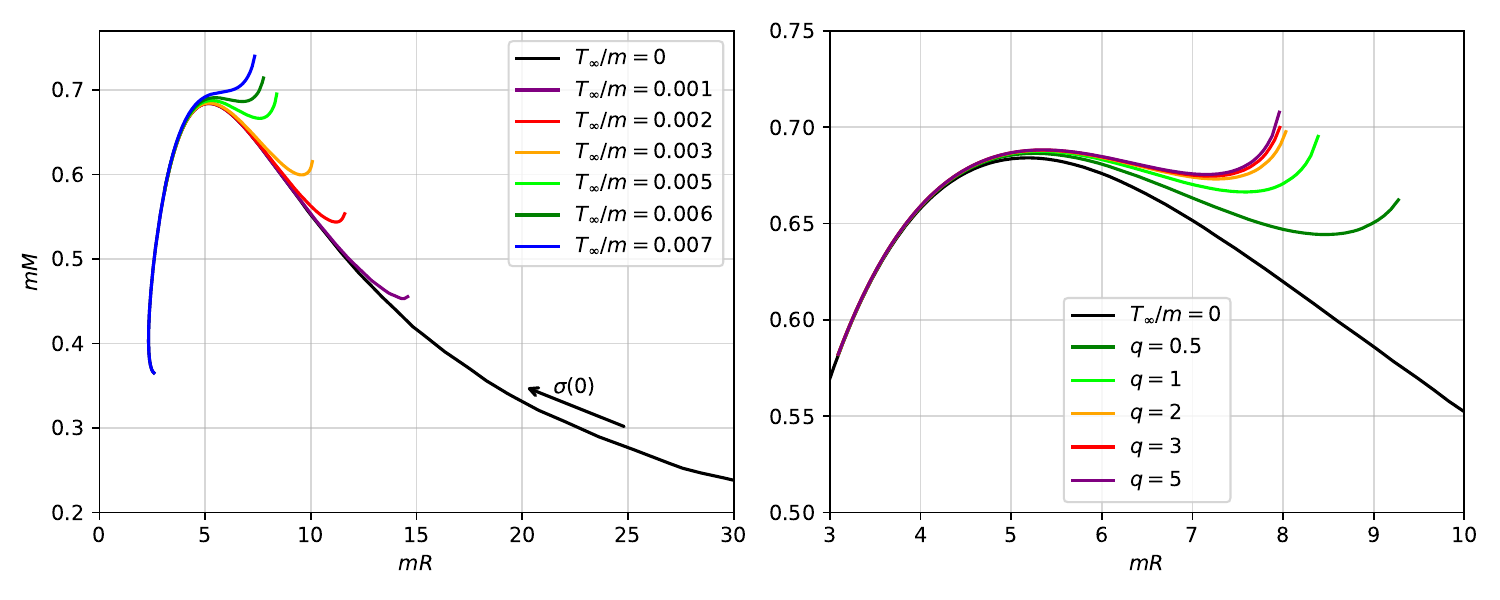}
    \caption{Mass-radius curves for self-interacting BS families with $\hat\lambda = 10$ using the interpolated equation of state ~\eqref{eq:magic_equation of state}, with fixed $q = 1$ and varying temperature (left) and at fixed $T_\infty/m = 0.005$ 
    varying $q$ (right) with the zero-temperature case included for reference. In the left panel we indicate the direction of increasing central condensate amplitude with an arrow.
    }
    \label{fig:l10_MR}
\end{figure}

Here, we show some results computed using the equation of state~\eqref{eq:magic_equation of state} in full thermal equilibrium (i.e., without enforcing an arbitrary cutoff in the redshifted temperature).
We show mass-radius curves for a selection of BS families in Fig.~\ref{fig:l10_MR}, focusing on the effects of changing the temperature and the power used in the interpolated equation of state's $q$-norm.
For large central amplitudes $\sigma(0)$, corresponding to more compact stars, families at finite temperature approach the zero-temperature limit. 
Less compact stars, however, are more affected by the non-zero temperature, and departure from the zero-temperature curve occurs at larger values of $\sigma(0)$ for larger values of the temperature.

For sufficiently low temperatures, this has the effect of introducing an additional local minimum in the BS mass $M(R)$ curve.
Rigorously establishing the linear stability of our finite-temperature families would require a complicated perturbative analysis.
However, if we assume that the linear stability is the same as for zero-temperature BSs in the region where the curves closely agree, then the so-called critical point method (see Ref.~\cite{Santos:2024vdm}) suggests that BSs beyond this new local minimum are unstable.
Indeed, shortly after this minimum, our method stops being able to converge to BS solutions entirely, although we cannot rule out their existence.

For sufficiently large temperatures, the locally maximal mass marking the transition from stable to unstable branches itself disappears.
Above a certain temperature, then, it seems that there are no stable BS models whatsoever.
Thus, one of our results is that \textit{for a given interaction strength, there exists a maximum temperature that stable, spherically symmetric boson stars can attain}.

\medskip
Of course, since our interpolation prescription for the equation of state is somewhat \textit{ad hoc}, it is desirable to determine to what extent our BS solutions depend on the arbitrary choice $q$. 
The second panel in Fig.~\ref{fig:l10_MR} gives an example addressing this: while there are quantitative differences between families computed using different $q$-values, the same qualitative behaviour is seen across a broad range of $q$-values.
Furthermore, as $q$ increases there is seeming convergence to a fixed family--- which is no surprise, as the limit $q \rightarrow \infty$ corresponds to a hard transition from the phononic to the non-interacting equations of state as soon as $P_\mathrm{gas} < P_\mathrm{ph}$.

\begin{figure}
    \includegraphics[width=\linewidth]{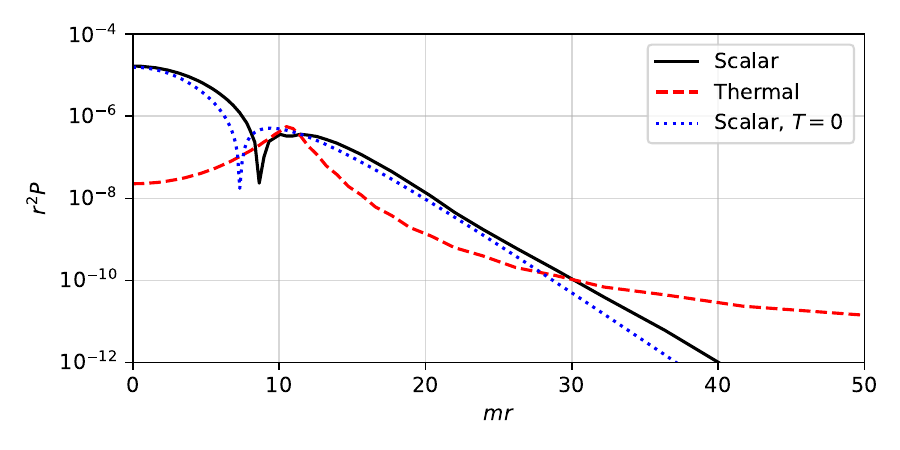}
    \caption{Example profile of the scalar and thermal components of the pressure against areal radius $r$ using the equation of state ~\eqref{eq:magic_equation of state} with $q = 5$, for a massive BS with $\hat\lambda = 100,$ $\sigma(0) = 0.02$, $T_\infty / m = 0.005$. Note that $P_\mathrm{scalar}$ crosses zero at $mr \sim 8$ and is negative for larger radii. We also include the scalar pressure for the model with the same central amplitude at zero temperature for reference.
    }
    \label{fig:pressure_profiles}
\end{figure}

To gain some more intuition for the stellar structure, in Fig.~\ref{fig:pressure_profiles} we show radial profiles of the scalar and thermal components of the pressure.
The model is chosen close to the smallest central amplitude value attainable for $T_\infty = 0.005$--- i.e. where the thermal corrections are at their largest.
We see that the thermal pressure reaches its peak near the ``surface'' of the star, where the scalar pressure becomes negative and the condensate amplitude has decayed to around $2.5 \%$ its original value. 

\begin{figure}
    \includegraphics[width=\linewidth]{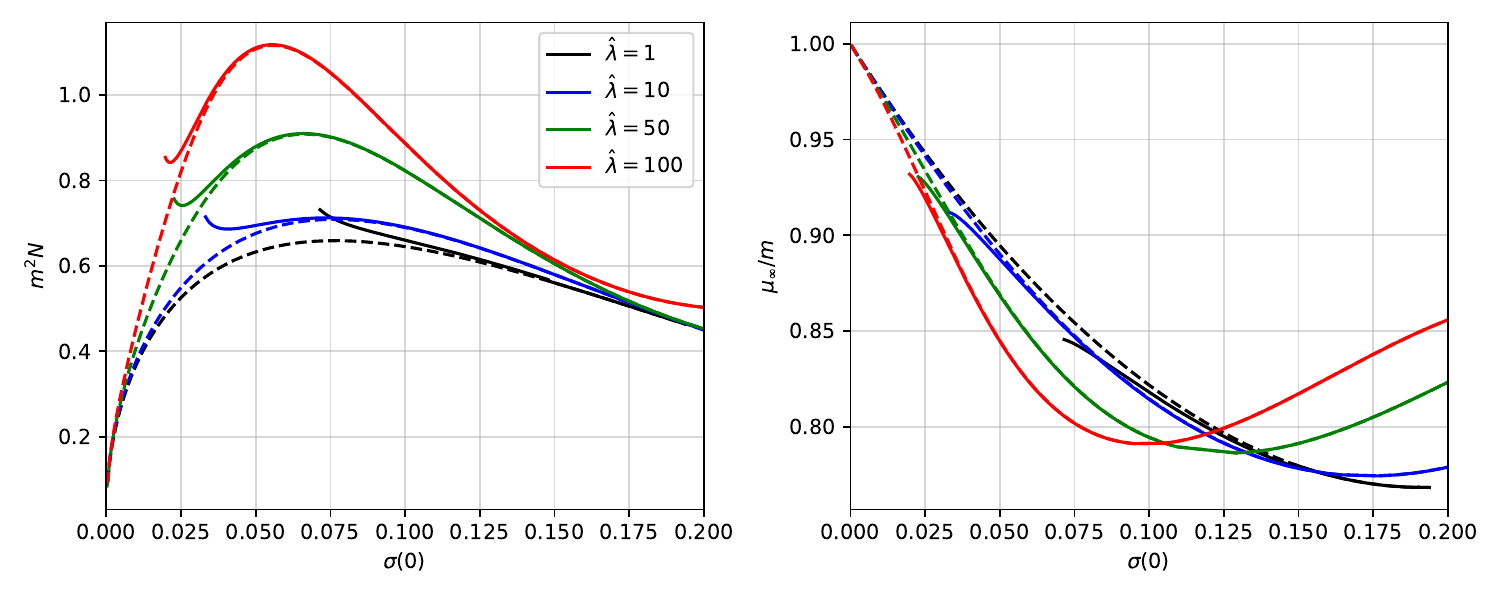}
    \caption{Particle number 
    $N$ (left) and frequency $\mu_\infty$ (right) for BSs with varying interaction strength, at zero temperature (dashed lines) and temperature $T_\infty = 0.005$ (solid lines). The interpolated equation of state \eqref{eq:magic_equation of state} with $q = 1$ is used in all cases.
    }
    \label{fig:varying_lambdas}
\end{figure}

Next, we discuss the dependence of the BS families on the strength of the quartic interaction $\hat\lambda$. In Fig.~\ref{fig:varying_lambdas}, we show the particle number and BS frequency as functions of the central amplitude for varying interaction strengths at fixed temperature.
We see that the maximum temperature to which stable BSs can be raised increases, at first, with increasing $\hat\lambda.$
Intuitively, this seems reasonable for the same reason that the maximum mass (and compactness) achievable on the stable branch increases with the interaction strength: the repulsive self-interaction allows one to balance a larger energy density in the stellar interior.

\begin{figure}
    \includegraphics[width=\linewidth]{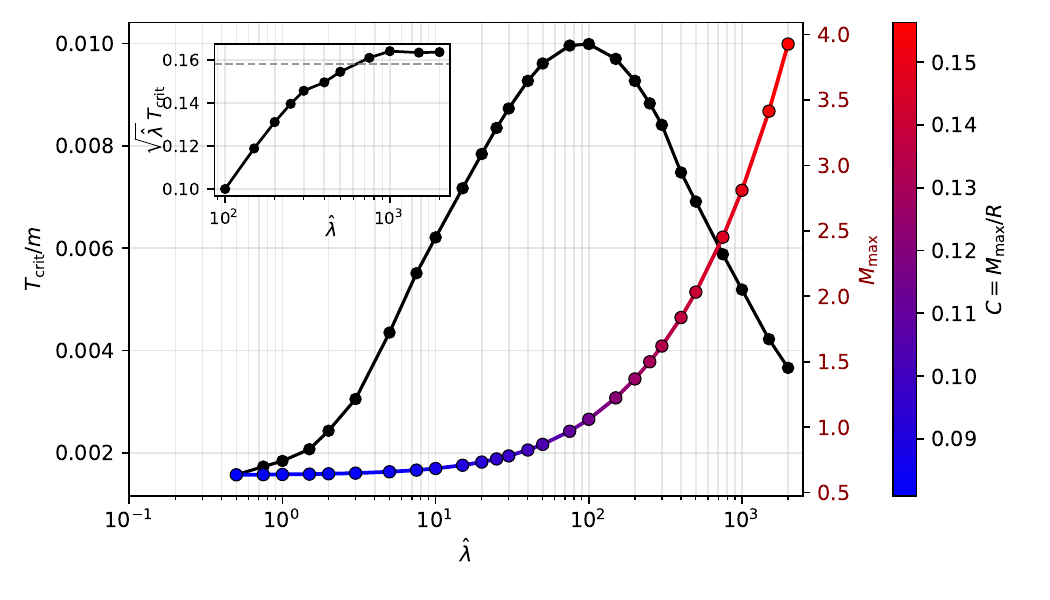}
    \caption{The critical temperatures $T_\mathrm{crit}$ above which the perturbatively stable BS branch totally disappears against $\hat{\lambda}$, along with the maximum BS masses (colored by their compactness) in the corresponding zero-temperature family for reference. The inset shows the approach of $\sqrt{\hat\lambda}T_\mathrm{crit}$ to a constant value close to the limiting zero-temperature compactness $C \sim 0.158$, which we mark with a grey dashed line.
    }
    \label{fig:critical_temps}
\end{figure}

However, above $\hat\lambda \approx 100$, the maximum temperature which supports a perturbatively stable branch begins to \textit{decrease}, which we show in Fig.~\ref{fig:critical_temps}.
We can understand this seemingly counterintuitive fact in terms of the large-$\hat\lambda$ limit of the self-interacting BS family, where the matter approaches a configuration that can be described as a polytropic fluid~\cite{Colpi_1986}.
There, the radius and mass of the maximum-mass configuration both scale linearly with $\sqrt{\hat\lambda}$, so that the compactness $C = M / R$ approaches a constant value $\sim 0.158$.
We assume that at the critical temperature $T_\mathrm{crit}$, the thermal wavelength $\sim T_\mathrm{crit}^{-1}$ becomes comparable to the scale $a^{-1}$ set by the redshifted surface gravity, $\kappa = \alpha a \sim M/R^2 = C/R$. This suggests $T_\mathrm{crit} \sim C/R$, which scales as $\hat\lambda^{-1/2}$ in the large-$\hat\lambda$ limit, where $C$ approaches a constant and $R \propto \sqrt{\hat\lambda}$.
Indeed, we find that $\sqrt{\hat\lambda}T_\mathrm{crit}$ rapidly approaches a constant $\sim 0.164$ for $T > 100$--- remarkably close to the limiting $C \approx 0.158$, as we show in the inset of Fig.~\ref{fig:critical_temps}.
Thus, this simple approximation appears to capture the key mechanism taking effect at large $\hat\lambda$.

These arguments suggest differing dynamical fates for the instabilities corresponding to $T > T_\mathrm{crit}$: for $\hat\lambda \ll 100$ we would expect collapse to a BH, while for $\hat\lambda \gg 100$ we would expect ejection of matter, possibly leaving behind a stable remnant at lower temperature.
We leave testing these expectations for future work.

\subsection{Effect of introducing explicit tapering to the thermal pressure}
Because the profile of a BS decays exponentially in the asymptotic region, there is no ``hard surface'' outside of which we have an exact vacuum spacetime, as is the case for NSs constructed at finite temperature~\cite{Kaplan:2013wra, Logoteta:2020yxf}.
Our thermal pressure therefore extends formally to spatial infinity, although in practice it is exponentially suppressed by a factor $e^{(\mu_\infty - m) / T_\infty} $ so that it does not compromise asymptotic flatness on our compactified grid by a non-negligible amount.
Nonetheless, although use of the smooth interpolated equation of state \eqref{eq:magic_equation of state} evades the singular behaviour of the phonon speed in the far-field regime, we may worry that its inclusion of a thermal pressure present throughout the entire spacetime introduces unphysical effects to our models.
To check this, we compute models in which the thermal pressure is suppressed at large radii as follows. 
First, we pick a value $p \in (0, 1).$
For each model we construct, starting from the one at zero temperature, we determine the radius $R_p$ such that the aspect mass $m_a$ satisfies $m_a(R_p) = p M$.
At radii $r > R_p$, the thermal pressure of the next model computed is then suppressed by a factor 
\begin{equation}
   f(r) =  \exp\left( - \frac{16(r - R_p)^2}{R_p^2} \right). \label{eq:suppression_factor}
\end{equation}

Thus, for $r > R_p$ the thermal pressure is made to rapidly fall, decaying by over $99\%$ by $r = 2R_p$.
In other words, larger $p$ leads to inclusion of the ``thermal bath'' at a larger radius in the far-field regime, with the limit $p \rightarrow 1$ corresponding to the removal of suppression.
Thermodynamic conjugate variables are still computed self-consistently, using the full equation of state with \eqref{eq:suppression_factor} included.

\begin{figure}
    \includegraphics[width=\linewidth]{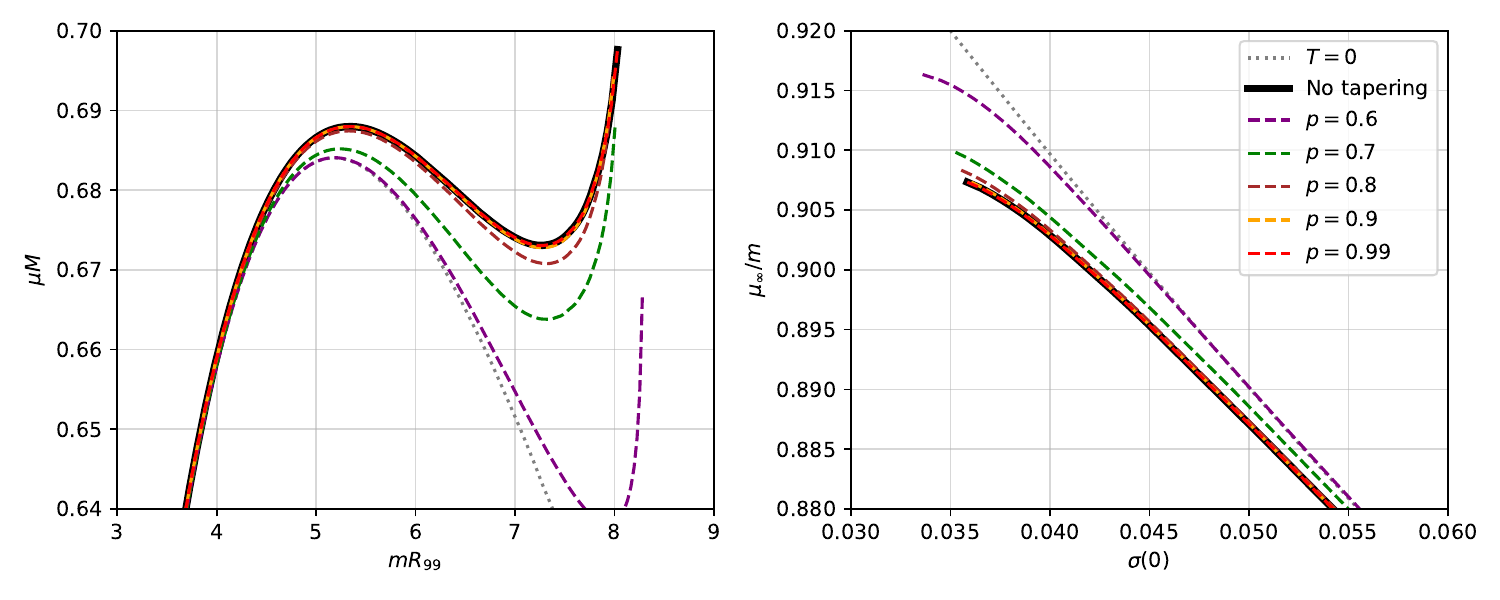}
    \caption{ Mass-radius (left) and frequency-central amplitude (right) curves for a BS family with $\hat\lambda = 10$, $q = 2$, comparing results obtained using the suppression factor \eqref{eq:suppression_factor} with different cutoff factors $p$ to those obtained without tapering. The zero-temperature curve is included as a reference.
    }
    \label{fig:tapering_comparisons}
\end{figure}

We show example comparisons of families computed with and without the suppression factor (for varying $p$) in Fig.~\ref{fig:tapering_comparisons}.
While the suppression factor clearly has a significant effect for small $p$, we see that even with $p = 0.9$ the families are nearly indistinguishable from the the no-tapering analogue.
This continuous nature of the $p\rightarrow 1$ limit raises our confidence that the nonzero asymptotic pressure included in our compactified grid does not introduce significant unphysical effects.
Furthermore, the effect of the suppression for small $p$ is intuitive: as we manually exclude more and more of the thermal bath, we obtain results comparable to lowering the overall temperature (cf. Fig.~\ref{fig:pressure_profiles}, which shows that the untapered thermal pressure peaks at finite radius).
Thus, while BSs formed from dynamical processes such as gravitational cooling or a binary merger would naturally not be in full thermal equilibrium in practice, we nonetheless expect that they would approach the configurations we have constructed at late times even as they slowly radiate into their environments.
We hope to address this point more directly in future work involving dynamical evolutions of the equations of motion~\eqref{EoMs}.

\section{Conclusions}
We have presented, for the first time, a thermodynamic formalism appropriate for the construction of boson stars at finite temperature, in which all of the standard phenomenology is retained in the $T \rightarrow 0$ limit. 
By showing that the excitation spectrum of the usual complex-scalar-field theory is phononic, we have demonstrated that an effective superfluid theory of Gross-Pitaevskii type is appropriate for achieving this. 
General equations of motion and equilibrium conditions for this theory have been presented.
Working within this formalism, we have presented results showing the thermal corrections to spherically symmetric BSs for which we have prescribed an equation of state that assumes that the superfluid behaves as a self-interacting phonon gas in the stellar bulk, and as a non-interacting Boltzmann gas in the far-field region.
Under these assumptions, we have found that thermal effects tend to destabilize self-interacting boson stars, with the stable branch that connects smoothly to Minkowski space in the $T = 0$ case being truncated below a certain compactness at finite temperature.
For a given interaction strength, above a certain temperature the stable branch vanishes entirely.
We find that this temperature peaks at interaction strength $\hat\lambda \approx 100$ and scales as $1 / \sqrt{\hat\lambda}$ in the large-$\hat\lambda$ limit.

Our results open the door to various further investigations of thermal effects on popular models of dark matter and exotic compact objects.
One particularly promising follow-up concerns rotating BSs, which have quantized angular momentum in the zero-temperature case~\cite{Kleihaus:2005me}, and which can be dynamically stable with (but not without) scalar self-interactions~\cite{Di_Giovanni_2020, Siemonsen_2021}.
The quantized angular momentum gives the energy density profiles of rotating BSs is toroidal, making them difficult to form from binary mergers or other means as the vortex number of the initial data must be nonzero \cite{Siemonsen:2023hko}.
These features somewhat limit the extent to which BSs can be realistically expected to mimic the full phenomenology of general Kerr BHs.
We anticipate that our finite-temperature formalism will allow us to overcome these topological limitations, constructing rotating BSs with zero vortex number and non-quantized angular momenta at finite temperature. 
Another natural direction for future work is to move beyond equilibrium solutions in the finite-temperature formalism, either perturbatively or by a full nonlinear evolution of the equations of motion in numerical relativity.
This would be particularly interesting in light of the ``gravitational cooling'' mechanism~\cite{Seidel:1993zk, Marks:2026yle} by which equilibrium BSs form and its connection to binding energy. 
It would also be interesting to determine whether our formalism can be extended to exotic compact objects with similar matter models, such as Proca stars~\cite{Brito_2016}, which consist of a massive self-gravitating vector boson.

\section*{Acknowledgments}

We are grateful to William Cook for useful discussions. G.A.M. is supported by the Cambridge Trust at the University of Cambridge. LG is supported by a MERAC Foundation prize grant, an Isaac Newton Trust Grant, and funding from the Cambridge Centre for Theoretical Cosmology. 
A.S. is supported by funding through the Slovenian Research Agency under contract no. SN-ZRD/22-27/510 and ARIS project N1-0465.
S.J.S. is supported by the Centre for Doctoral Training at the University of Cambridge funded through STFC (ST/W006812/1, 2882538).
This work has been supported by STFC Research Grant No. ST/V005669/1. We acknowledge support by the NSF Grants No.~PHY-090003, No.~PHY-2513337 and No.~AST-2307146, DiRAC project APP53028 - ExGraves, STFC capital Grants No.~ST/P002307/1, No.~ST/R002452/1, No.~ST/I006285/1 and No.~ST/V005618/1, STFC operations Grant No.~ST/R00689X/1. Computations were done on the DiRAC Data Intensive services CSD3 at the University of Cambridge's University Information Services, the DiRAC Memory Intensive service Cosma8, Cosma7 at Durham University's Institute for Computational Cosmology, Swirles and Fawcett
of the University of Cambridge's Department of Applied Mathematics and Theoretical Physics, Stampede 3
of the Texas Advanced Computing Center, and Expanse at the San Diego Supercomputing Center.
CSD3, Cosma 7 and Cosma 8 are managed on behalf of the STFC DiRAC HPC Facility funded by BEIS, UKRI and STFC capital funding, Durham University and STFC operations grants.

\section*{Data Availability}
The code and data needed to reproduce results in this work are available at this repository: \href{https://github.com/GarethAMarks/Finite_Temp_Relaxer}{FiniteTempRelaxer}

\appendix
\section{Stability of the condensate to high-energy scalar-field fluctuations}\label{appAAA}

Instead of rewriting $\Delta U/\gamma
=
\Delta p^0
-
v\,\Delta p^1 \geq 0$ directly as an upper bound on $v$, let us keep it in its original form. This is convenient because, after subtracting $\mu_S \Delta N=0$, and expanding to second order in the fluctuation $f$, the condition $\Delta U/\gamma \geq 0$ reduces to the non-negativity of a quadratic form:
\begin{equation}
\int dx 
\begin{pmatrix}
f_R & \partial_t f_R & \partial_x f_R & \partial_t f_I & \partial_x f_I
\end{pmatrix}
\begin{bmatrix}
2\sigma^2 V'' & 0 & 0 & 0 & -2v\mu_S \\
0 & 1 & v & 0 & 0 \\
0 & v & 1 & 0 & 0 \\
0 & 0 & 0 & 1 & v \\
-2v\mu_S & 0 & 0 & v & 1
\end{bmatrix}
\begin{pmatrix}
f_R \\ 
\partial_t f_R \\ 
\partial_x f_R \\ 
\partial_t f_I \\ 
\partial_x f_I
\end{pmatrix}
\geq 0 \, ,
\end{equation}
where we have split the perturbation into its real and imaginary parts, $f=f_R+if_I$. Requiring the $5\times5$ matrix to be non-negative definite imposes constraints on its principal minors. One finds that all such conditions are automatically satisfied provided the most restrictive one holds, namely
\begin{equation}\label{ilbotto}
\sigma^2 V'' \left(\frac{1}{v^2}-1 \right)-2\mu_S^2 \geq 0 \, .
\end{equation}
In particular, this implies that $V''\geq 0$ (a condition that, we recall, was required to ensure that $0\leq \cph^2\leq 1$). Moreover, using the expression \eqref{phonospeed} for the phonon speed, equation \eqref{ilbotto} can be rearranged into $v^2 \leq \cph^2$, as expected.

\section{The density of normal particles}\label{optimism}

It is sufficient to show that, for a single long-wavelength phonon (as defined in section \ref{longwavelengthphonons}) propagating in the positive $x^1$ direction in the superfluid rest frame, the integrated particle flux is proportional to the momentum carried by the excitation,
\begin{equation}
\int \Delta J^1 d^3x
=
\mu_S^{-1}(1-\cph^2)\int \Delta T^{01} d^3x .
\end{equation}
Using the expressions derived in section \ref{longwavelengthphonons}, and assuming that the perturbation is compactly supported, we obtain
\begin{equation}
\begin{split}
\dfrac{\displaystyle\int \Delta J^1 d^3 x}{\displaystyle\int \Delta T^{01} d^3 x}
&=
\dfrac{\displaystyle\int i f \partial_x \Bar{f}\, dx}
{\displaystyle\int \left[i\mu_S f\partial_x \Bar{f}-\mathfrak{Re}(\partial_t f \partial_x\Bar{f})\right] dx}
\\
&=
\dfrac{\displaystyle\int 2 f_R \partial_x f_I\, dx}
{\displaystyle\int \left[2\mu_S f_R \partial_x f_I-\partial_t f_R \partial_x f_R-\partial_t f_I \partial_x f_I\right] dx}.
\end{split}
\end{equation}
Using the long-wavelength relation \eqref{longrelation}, and discarding third orders in derivatives,
we obtain
\begin{equation}
\dfrac{\displaystyle\int \Delta J^1 d^3 x}{\displaystyle\int \Delta T^{01} d^3 x}
=
\dfrac{\displaystyle\int \frac{2\mu_S}{\sigma^2 V''}\cph (\partial_x f_I)^2\, dx}
{\displaystyle\int \left[\frac{2\mu_S^2}{\sigma^2 V''}\cph (\partial_x f_I)^2+\cph (\partial_x f_I)^2\right] dx}
=
\dfrac{1}{\mu_S}(1-\cph^2),
\end{equation}
as claimed.

\section{Equilibrium conditions}\label{appBBB}

We write the functional \eqref{ThermodynamicFunctionakl} as $\Phi=\int \varphi^\mu d^3\Sigma_\mu$, with
\begin{equation}
\varphi^\mu =P\beta_\star^\mu +\left[s+\alpha_\star n +\beta_\star^\nu u_\nu (Ts{+}\mu n)\right] u^\mu +Y\nabla^\mu \sigma \beta_\star^\nu \nabla_\nu \sigma +\Upsilon \nabla^\mu \psi (\beta_\star^\nu \nabla_\nu \psi+\alpha_\star) \, .
\end{equation}
Let us now perform a first-order variation of this four-current at fixed metric. The result is
\begin{equation}\label{tonguetwist}
\begin{split}
\delta \varphi^\mu ={}& \left[ s\delta T +n\delta \mu +F \sigma \delta \sigma-Y \nabla_\nu \sigma \nabla^\nu \delta\sigma -\Upsilon \nabla_\nu \psi \nabla^\nu \delta\psi   \right]\beta_\star^\mu\\
&+\left[s+\alpha_\star n +\beta_\star^\nu u_\nu (Ts{+}\mu n)\right] \delta u^\mu+\left[\delta s+\alpha_\star \delta n +\beta_\star^\nu \delta u_\nu (Ts{+}\mu n)+\beta_\star^\nu  u_\nu (T\delta s{+}s\delta T{+}\mu \delta n{+}n\delta\mu)\right] u^\mu \\
&+ (\delta Y \nabla^\mu \sigma +Y\nabla^\mu \delta \sigma)\beta_\star^\nu \nabla_\nu \sigma  +Y \nabla^\mu\sigma \beta_\star^\nu \nabla_\nu \delta \sigma\\ 
&+ (\delta\Upsilon \nabla^\mu \psi+\Upsilon \nabla^\mu \delta\psi) (\beta_\star^\nu \nabla_\nu \psi+\alpha_\star)+\Upsilon \nabla^\mu \psi \beta_\star^\nu \nabla_\nu \delta \psi\, .\\
\end{split}
\end{equation}
Requiring extremization with respect to fluctuations $\delta u^\mu$ suggests that we set $u^\mu\,{\propto}\, \beta_\star^\mu$ (normalization forces $u_\nu \delta u^\nu {=}0$) and $s+\alpha_\star n +\beta_\star^\nu u_\nu (Ts{+}\mu n)\,{=}\,0$. From this, we immediately obtain $u^\mu/T=\beta_\star^\mu$ and $\mu/T=\alpha_\star$. But since $\beta_\star^\mu$ is a Killing vector and $\alpha_\star$ is a constant, we recover the Tolman and Klein laws in \eqref{equilibriuzzo}. Similarly, the term proportional to $\nabla^\mu \delta\psi$ points in arbitrary directions, so that extremization with respect to fluctuations of $\delta\psi$ requires $\beta_\star^\nu\nabla_{\nu} \psi+\alpha_\star=0$, or, equivalently, $u^\nu \nabla_\nu \psi=-\mu$, which is the Josephson relation. Thus, \eqref{tonguetwist} simplifies to
\begin{equation}\label{alwaysbusy}
\delta \varphi^\mu =  F \sigma \delta \sigma \beta_\star^\mu  +Y (\beta_\star^\nu \nabla^\mu\sigma- \beta_\star^\mu\nabla^\nu \sigma) \nabla_\nu \delta \sigma+\Upsilon (\beta_\star^\nu\nabla^\mu \psi-\beta_\star^\mu\nabla^\nu \psi) \nabla_\nu \delta \psi\, .
\end{equation}
Finally, we can manipulate the second and third term as follows (using the fact that $\nabla_\nu \beta_\star^\nu=0$):
\begin{equation}
\begin{split}
& Y (\beta_\star^\nu \nabla^\mu\sigma- \beta_\star^\mu\nabla^\nu \sigma) \nabla_\nu \delta \sigma= \nabla_\nu (2Y \beta_\star^{[\nu} \nabla^{\mu]}\sigma \, \delta \sigma)+  [\beta_\star^\mu \nabla_\nu(Y\nabla^\nu \sigma)-\mathfrak{L}_{\beta_\star}(Y\nabla \sigma)^\mu]\delta \sigma \, , \\
& \Upsilon (\beta_\star^\nu\nabla^\mu \psi-\beta_\star^\mu\nabla^\nu \psi) \nabla_\nu \delta \psi =\nabla_\nu(2\Upsilon \beta_\star^{[\nu}\nabla^{\mu]} \psi \, \delta \psi) + [\beta_\star^\mu \nabla_\nu( \Upsilon\nabla^\nu \psi)-\mathfrak{L}_{\beta_\star} (\Upsilon\nabla \psi)^\mu] \delta \psi \, . \\
\end{split}
\end{equation}
Plugging these relations into \eqref{alwaysbusy}, invoking the Klein-Gordon equations $\nabla_\nu (Y\nabla^\nu \sigma)+F\sigma=0$ and $\nabla_\nu (\Upsilon \nabla^\nu \psi)=0$, we arrive at 
\begin{equation}\label{alwaysbusy2}
\delta \varphi^\mu =2\nabla_\nu Z^{[\mu \nu]} -\mathfrak{L}_{\beta_\star} (Y\nabla \sigma)^\mu \, \delta \sigma -\mathfrak{L}_{\beta_\star} (\nabla \psi)^\mu \, \Upsilon\delta \psi
\, , 
\end{equation}
with $Z^{[\mu \nu]}=Y \beta_\star^{[\nu} \nabla^{\mu]}\sigma \, \delta \sigma+\Upsilon \beta_\star^{[\nu}\nabla^{\mu]} \psi \, \delta \psi$. However, the Lie derivatives of $Y$, $\nabla\sigma$ and $\Upsilon$ all vanish by stationarity (recall: $\mathfrak{L}_{\beta_\star}\text{observables}=0$). Moreover, $\mathfrak{L}_{\beta_\star}d\psi=(d\iota_{\beta_\star}+\iota_{\beta_\star}d)d\psi=d(\iota_{\beta_\star}d\psi)=d(\beta_\star^\nu \nabla_\nu \psi)=d\alpha_\star=0$. Thus, we are left with $\delta\varphi^\mu=2\nabla_\nu Z^{[\mu \nu]}$. Plugging this into the integral for $\delta\Phi$, and invoking Gauss' theorem \cite[\S 3.3.3]{PoissonToolkit2009pwt}, we obtain
\begin{equation}
\delta\Phi= \oint_{\text{Boundaries}} (Y \beta_\star^{[\nu} \nabla^{\mu]}\sigma \, \delta \sigma+\Upsilon \beta_\star^{[\nu}\nabla^{\mu]} \psi \, \delta \psi)d^2\mathcal{S}_{\mu \nu}\, .
\end{equation}
For an isolated star, the boundary can be taken at spatial infinity, where $\delta\sigma$ and $\delta\psi$ are assumed to vanish, giving $\delta\Phi=0$.

This shows that the states \eqref{equilibriuzzo} make the thermodynamic potential \eqref{ThermodynamicFunctionakl} stationary. Demonstrating that these configurations correspond to genuine entropy maxima would require analyzing the second variation, which lies beyond the scope of the present work. Here we simply note that the resulting conditions are a finite-temperature generalization of the stability criterion \eqref{ilbotto} (and thus of \eqref{landaucritOnsoundspedd}), and have been studied extensively in \cite{GavassinoSolovievCriticalSurfaces:2025zmy}, in the particular case where $Y=1$ and $\Upsilon=\sigma^2$.

\section{Convergence}\label{convergence_app}
\begin{figure}[h!]
    \includegraphics[width=\linewidth]{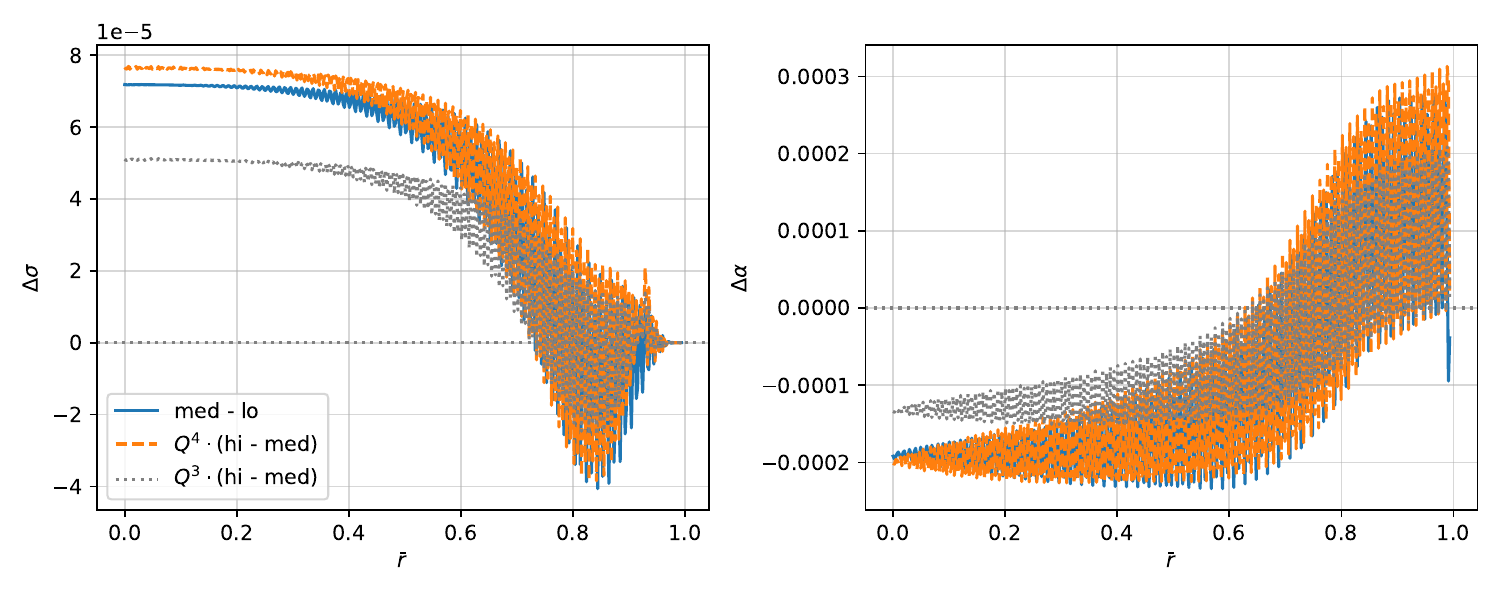}
    \caption{ Errors in the condensate amplitude (left) and lapse profiles (right) as a function of the compactified radius $\bar{r}$ for a BS with $\hat\lambda = 10$, $\sigma_0 = 0.04$, $T_\infty = 0.005$. Low, medium, and high resolutions correspond to relaxations performed with 200, 300, and 450 gridpoints, respectively. The error between the highest two resolutions is multiplied by the convergence factor $Q^4$, here $Q = 1.5$, to show convergence at approximately fourth order; we also show a third-order factor as a visual aid.
    }
    \label{fig:ft_convergence}
\end{figure}

In this appendix, we briefly discuss the convergence of our numerical results with increasing resolution. 
Our relaxation code is discretized using fourth-order-accurate stencils, so we expect convergence at fourth order so long as truncation error from our discretization scheme dominates our residuals.
In Fig.~\ref{fig:ft_convergence}, we show a representative example of the approximately fourth-order convergence in both matter and metric profiles for a BS with relatively significant finite-temperature corrections.
Here, the total residual magnitude is less than $10^{-10}$ for each resolution.
This robust convergence raises our confidence in the accuracy of our numerical results, including in parameter space regions where finite-temperature corrections introduce significant deviation from the zero-temperature family.

\bibliography{Biblio}

\label{lastpage}
\end{document}